\documentclass[aps,prl,11pt,onecolumn,superscriptaddress]{revtex4-2}
\usepackage{graphicx}
\usepackage{amsmath,amsfonts}
\usepackage[T1]{fontenc}
\usepackage{siunitx}
\usepackage{color}
\usepackage{ulem}
\usepackage{braket}
\usepackage{comment}
\usepackage{soul}
\usepackage[breaklinks]{hyperref}

\hypersetup{colorlinks=true,citecolor=blue,linkcolor=blue,urlcolor=blue} 

\newcommand{\upsub}[1]{\sb{\mathrm{#1}}}
\newcommand{\upsup}[1]{\sp{\mathrm{#1}}}

\newcommand{\degs}{$^{\circ}$~}

\newcommand{\kk}{\mathbf{k}}

\newcommand{\KK}{\mathbf{K}}

\begingroup\lccode`~=`_\lowercase{\endgroup\let~\upsub}
\begingroup\lccode`~=`^\lowercase{\endgroup\let~\upsup}

\AtBeginDocument{%
	\catcode`_=12 \catcode`^=12
	\mathcode`_="8000
	\mathcode`^="8000
}

\begin{document}


	\title{The coherent layer breathing mode modulates exciton hybridization in a moiré heterobilayer}

    \author{Armando Genco}
    \thanks{These authors contributed equally to this work.}
    \email{armando.genco@unipi.it}
 	\affiliation{Dipartimento di Fisica, Politecnico di Milano, Piazza Leonardo Da Vinci 32, 20133 Milano, Italy}
    \affiliation{Dipartimento di Fisica, Università di Pisa, Largo Bruno Pontecorvo 3, 56127 Pisa, Italy}

    \author{Charles J. Sayers}
        \thanks{These authors contributed equally to this work.}
    \affiliation{Dipartimento di Fisica, Politecnico di Milano, Piazza Leonardo Da Vinci 32, 20133 Milano, Italy}
        
  	\author{David A.\ Ruiz-Tijerina}
        \affiliation{Departamento de Física Química, Instituto de Física, Universidad Nacional Autónoma de México, Ciudad de México, C.P., 04510 México}
	
    \author{Alessandro Baserga}
        \affiliation{Dipartimento di Fisica, Politecnico di Milano, Piazza Leonardo Da Vinci 32, 20133 Milano, Italy}

    \author{Charalambos Louca}
    \affiliation{Dipartimento di Fisica, Politecnico di Milano, Piazza Leonardo Da Vinci 32, 20133 Milano, Italy}
	\affiliation{School of Mathematical and Physical Sciences, University of Sheffield, Hounsfield Road, S3 7RH, Sheffield, UK}
    
    \author{Xuerong Hu}
	\affiliation{School of Mathematical and Physical Sciences, University of Sheffield, Hounsfield Road, S3 7RH, Sheffield, UK}
    
    \author{Daniel J. Gillard}
	\affiliation{School of Mathematical and Physical Sciences, University of Sheffield, Hounsfield Road, S3 7RH, Sheffield, UK}
    
    \author{Astrid Weston}
	\affiliation{National Graphene Institute, University of Manchester, Oxford Road, Manchester M13 9PL, United Kingdom}
    \affiliation{Department of Physics and Astronomy, University of Manchester, Oxford Road, Manchester M13 9PL, United
Kingdom}

    \author{Matthew J. Hamer}
	\affiliation{National Graphene Institute, University of Manchester, Oxford Road, Manchester M13 9PL, United Kingdom}
    \affiliation{Department of Physics and Astronomy, University of Manchester, Oxford Road, Manchester M13 9PL, United
Kingdom}
	
    \author{Kenji Watanabe}
	\affiliation{Advanced Materials Laboratory, National Institute for Materials Science, 1-1 Namiki, Tsukuba, 305-0044, Japan}
 	
    \author{Takashi Taniguchi}
	\affiliation{Advanced Materials Laboratory, National Institute for Materials Science, 1-1 Namiki, Tsukuba, 305-0044, Japan}

    \author{Daniel Wolverson}
	\affiliation{Centre for Nanoscience and Nanotechnology, Department of Physics, University of Bath, BA2 7AY, Bath, UK}

    \author{Roman Gorbachev}
	\affiliation{National Graphene Institute, University of Manchester, Oxford Road, Manchester M13 9PL, United Kingdom}
    \affiliation{Department of Physics and Astronomy, University of Manchester, Oxford Road, Manchester M13 9PL, United
Kingdom}

    \author{Giulio Cerullo}
	\affiliation{Dipartimento di Fisica, Politecnico di Milano, Piazza Leonardo Da Vinci 32, 20133 Milano, Italy}
    \affiliation{CNR-IFN, Piazza Leonardo da Vinci 32, Milano, 20133, Italy}
        
    \author{Alexander I. Tartakovskii}
	\affiliation{School of Mathematical and Physical Sciences, University of Sheffield, Hounsfield Road, S3 7RH, Sheffield, UK}
 
     \author{Stefano Dal Conte}
    \email{stefano.dalconte@polimi.it}
	\affiliation{Dipartimento di Fisica, Politecnico di Milano, Piazza Leonardo Da Vinci 32, 20133 Milano, Italy}

	\date{\today}
	\maketitle

\noindent
\textbf{
Moiré superlattices in transition metal dichalcogenide (TMD) heterostructures provide a versatile platform for engineering correlated quantum phases and hybridized excitons. While twist-angle engineering and electrostatic gating enable static control of exciton hybridization, its manipulation on ultrafast timescales remains largely unexplored. Here, we employ broadband transient reflectivity spectroscopy to investigate the ultrafast response of high-energy moiré-hybridized B excitons in $\text{MoSe}_2/\text{WS}_2$ heterostructures. For a small interlayer twist-angle ($1.8^\circ$), we observe strong, long-lived coherent oscillations at $\sim 0.61\text{ THz}$, which we identify as the layer breathing mode (LBM), modulating the hybridized interlayer exciton signal by up to $\sim 25\%$.  No corresponding oscillations are observed in a $12^\circ$ heterobilayer. Remarkably, spectrally resolved amplitude and phase measurements reveal oppositely directed energy shifts of the predominantly intralayer and interlayer exciton branches, providing a distinctive spectroscopic signature of the periodic modulation of excitonic level repulsion. Microscopic zone-folding calculations reproduce the opposite shifts when the van der Waals gap and interlayer tunnelling strength are varied, linking the observed spectral dynamics to a periodic modulation of exciton hybridization by the LBM.  Analysis of the phase of the oscillations shows that the optical pump induces an initial compression of the heterobilayer. These results identify a microscopic mechanism linking coherent interlayer lattice motion to exciton hybridization and suggest a route towards all-optical control of moiré excitons on ultrafast timescales.}

\noindent

\section{Introduction}\label{sec:Introduction}

Monolayer transition metal dichalcogenides (TMDs) have emerged as a prominent platform for exploring many-body physics due to their reduced dielectric screening and enhanced Coulomb interactions, leading to the formation of exceptionally stable and strongly bound excitons \cite{wang2018colloquium,novoselov20162d}. 
By vertically stacking and twisting TMD monolayers to form heterostructures (HS), moiré superlattices can be created, which showcase excitonic, correlated, and topological quantum phenomena \cite{Mak2022,Li2025,Zhai_2025,Herrera_2025}. The twist angle and the lattice mismatch give rise to spatial variations in the local atomic registry which can be used to modulate interlayer tunnelling and band alignment, enabling the formation of arrays of localized moiré excitons as well as the resonant hybridization between intra- and interlayer excitons \cite{Jin2019, alexeev2019}. 
The moiré superlattice folds the electronic dispersions into a reduced Brillouin zone, where the moiré potential can produce nearly flat minibands. The resulting suppression of kinetic energy enhances Coulomb interactions, favouring correlated phases such as Mott insulating states and generalized Wigner crystals \cite{Regan2020,Zhou2021,Xiong2023, shimazaki2020strongly,tang2020simulation,wang2020correlated}. In twisted homobilayers, the spatially varying interlayer coupling has been shown to give rise to flat topological Chern bands and emerging magnetic order tunable via twist angle and electric fields \cite{Devakul2021,Li2021b}. Both integer and fractional quantum anomalous Hall states have been observed in twisted MoTe$_2$, demonstrating that moiré TMDs can host interaction-driven topological phases at zero applied magnetic field \cite{Cai2023}. 
The periodic moiré potential reshapes the phonon spectrum of  the constituent layers due to the coupling between phonon modes and the atomic reconstructions of the moiré pattern \cite{Lin2018,Quan2021,Lu2022,chuang2022emergent}, leading to the development of moiré phononic lattices \cite{oudich2024}. The sensitivity of both electronic and vibrational degrees of freedom to the local atomic registry suggests that coherent lattice motion could provide a powerful means of dynamically manipulating the electronic and excitonic properties of moiré HS.

Among the various manifestations of interlayer coupling, exciton hybridization is particularly sensitive to the microscopic details of the interface. When intralayer and interlayer excitons are brought into near resonance, interlayer carrier tunnelling leads to the formation of hybridized interlayer exciton states (hXs) \cite{hXPRB2019}, whose energies, oscillator strengths and layer compositions are determined by the interplay between the energy detuning of the bare excitons and their coupling strength. Owing to the strong dependence of interlayer tunnelling on the van der Waals gap, even small variations in the interlayer distance are expected to significantly modify exciton hybridization. This sensitivity makes hXs particularly attractive for both probing and controlling interlayer interactions on ultrafast timescales. 

Recent work has explored how to externally control moiré effects and exciton hybridization.
In addition to the twist angle engineering, interlayer hybridization can be tuned by applying an external electric field, which increases the energy band offsets between the layers \cite{leisgang2020giant,peimyoo2021electrical}, resulting in a slower population time of hXs \cite{lopriore2025electrically}. Moreover, applied pressure provides an additional means of tuning both the moiré phonon frequency and interlayer coupling \cite{pimenta2023pressure,xie2023pressure,xie2025pressure}.
Beyond the static tuning achieved through gate voltage and pressure, excitation with femtosecond laser pulses offers a route to dynamically modulate exciton properties in heterostructures in real time. In monolayer and multilayer TMDs, strong exciton–phonon coupling enables sensitive optical detection of coherent lattice vibrations through their modulation of excitonic resonances \cite{Jeong2016,Trovatello2020b,Mor2021,Sayers2023}.
Of particular interest in van der Waals HS are coherent layer breathing modes (LBMs), in which the constituent layers oscillate against each other along the out-of-plane direction, periodically modulating their separation and, consequently, their electronic coupling.

Coherent LBMs have been optically generated in a MoSe$_2$/WSe$_2$ HS giving rise to a weak picosecond reflectivity oscillation (about $0.1\%$ of the maximum transient signal amplitude) with a weak twist angle dependence of their amplitude. These oscillations have been interpreted as a strain-induced modulation of the MoSe$_2$ intralayer exciton resonance as a result of a variation of the interlayer distance \cite{Li2023}.
More recently, pronounced coherent interlayer breathing oscillations, with amplitudes reaching approximately $10\%$ of the maximum transient reflectivity signal, have been observed in nearly aligned WSe$_2$/WS$_2$ heterobilayers, whereas no detectable oscillations were found in a larger-angle sample \cite{Kim2024}. The mode stiffens with increasing pump fluence and softens with increasing gate-induced electron doping. The suppression of the oscillations at larger twist angles was qualitatively attributed to a reduced population of charge-separated carriers, while moiré-induced carrier localization was proposed to enhance the local electrostatic interaction in nearly aligned samples. However, the study did not establish a direct connection between moiré-induced exciton hybridization and the enhanced coherent interlayer oscillations.


In a moiré HS in which intralayer and interlayer excitons undergo strong resonant hybridization, a periodic modulation of the interlayer separation is expected to directly affect the carrier tunnelling matrix element and, consequently, the coupling between the two excitonic configurations. Because of excitonic level repulsion, an increase in the hybridization strength should drive the lower- and higher-energy hybridized exciton branches in opposite directions, while a decrease should bring them closer together. Such a correlated spectral response would provide a characteristic signature of the dynamic modulation of exciton hybridization. Resolving this mechanism, however, is experimentally challenging as it requires simultaneous access to the amplitude and phase of the coherent optical response across the entire manifold of hybridized exciton resonances.

In this work, we employ broadband femtosecond transient reflectivity spectroscopy to investigate the coherent modulation of high-energy moiré-hybridized B excitons in MoSe$_2$/WS$_2$ HS with different twist angles. By exploiting the resonant hybridization between the MoSe$_2$ intralayer B exciton and its interlayer counterpart,  we investigate how coherent variations of the interlayer separation dynamically modulate the coupling between these two excitonic configurations. We directly probe the sensitivity of the hybridized exciton manifold to coherent interlayer lattice motion. A LBM at approximately 0.61 THz induces pronounced, long-lived oscillations only in the small-twist-angle heterostructure, reaching approximately $25\%$ of the total transient signal amplitude. Importantly, spectrally resolved amplitude and phase measurements reveal two sharp $\pi$-phase reversals and oppositely oriented derivative-like spectral profiles, consistent with opposing energy shifts of the predominantly intralayer and interlayer exciton branches. A microscopic zone-folding theory reproduces these opposing shifts by accounting for the modulation of the interlayer tunnelling matrix element induced by the LBM. Comparison between experiment and theory enables us to quantify the phonon-induced modulation of the exciton hybridization strength. Together, our measurements and calculations establish coherent interlayer vibrations as a mechanism for the all-optical manipulation of exciton hybridization on sub-picosecond timescales.

\section{Results}\label{sec:Results}

\subsection{Static optical analysis of high energy moiré hybridized excitons}

\begin{figure}[ht]
	\includegraphics[width=1.0\linewidth,clip]{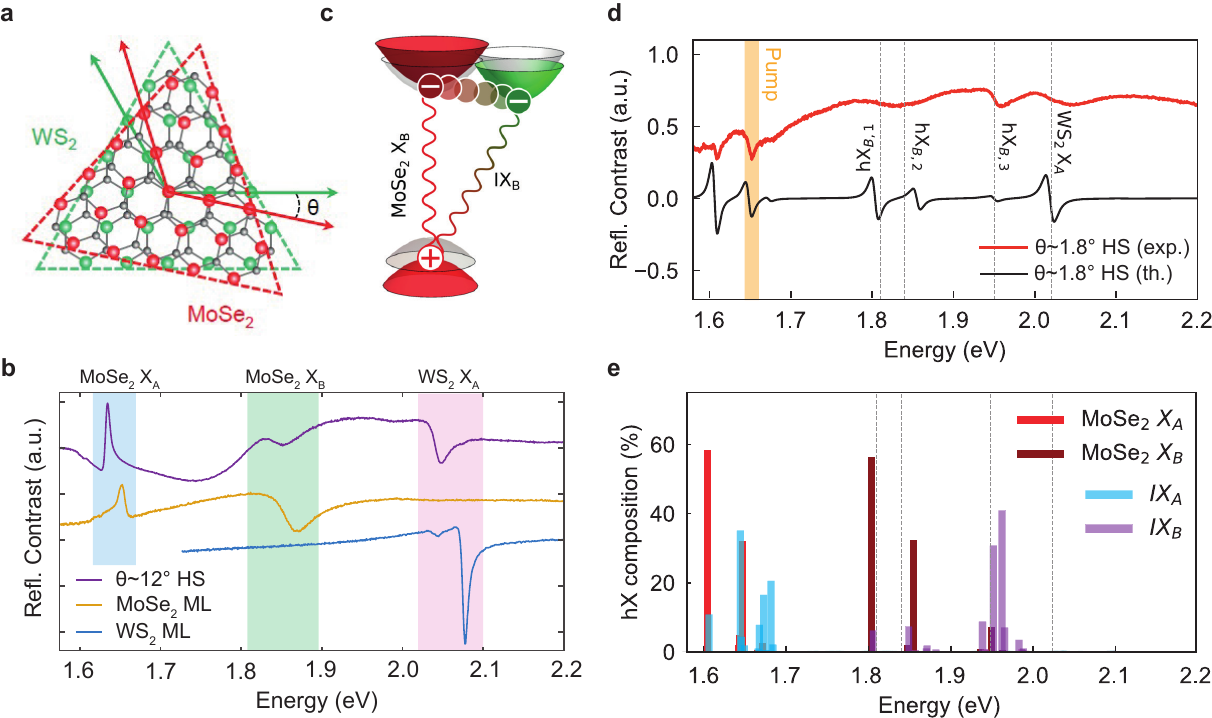}
	\caption{\label{fig:Fig1} \textbf{Static optical properties of the Moiré HS.} (a) Sketch of a moiré HS made of MoSe$_2$ and WS$_2$ MLs twisted by the angle $\theta$. (b) Comparison between the RC spectra of a large-twist-angle MoSe$_2$/WS$_2$ heterobilayer ($\sim 12^{\circ}$, purple line) and of the isolated MoSe$_2$ ML (orange line) and WS$_2$ ML (blue line). (c) Conceptualization of the hybridization between the interlayer B exciton (IX$_B$) and the intralayer B exciton of MoSe$_2$. (d) Experimental (red line) and theoretical (black line) RC spectra of a moiré MoSe$_2$/WS$_2$ HS with a small twist angle, $\sim 1.8^{\circ}$. The HS shows multiple spectral features ascribed to moiré hybridized interlayer excitons (hX) in both the A- and B-exciton spectral regions. (e) Histogram of the calculated intra- or interlayer excitonic fractions for the hybridized exciton states in the $1.8^{\circ}$ HS.}
\end{figure}

We fabricated MoSe$_2$/WS$_2$ HSs encapsulated in hBN with small ($\sim 1.8^{\circ}$) and large ($\sim 12^{\circ}$) twist angles between the TMD layers (Figure \ref{fig:Fig1}a). Further details on the HS fabrication procedures can be found in the Methods section. 
We first analyzed the static optical properties of the samples by performing reflectance contrast (RC) measurements at cryogenic temperatures (8 K) over a photon energy range from 1.58 eV to 2.2 eV, covering the spectral regions of the A and B excitons of MoSe$_2$ and the A exciton of WS$_2$. 
Figure \ref{fig:Fig1}b shows the RC spectra measured on the isolated WS$_2$ and MoSe$_2$ monolayers (MLs), and on the HS with the larger twist angle.
The HS spectrum closely reproduces the excitonic resonances of the constituent MLs, with only a slight redshift attributed to the modified local dielectric environment. This indicates that moiré-induced exciton hybridization is negligible at large twist angles.

When the twist angle of the HS is decreased to $ 1.8^{\circ}$, several additional resonances appear in the spectral regions of the constituent ML excitons (Fig. \ref{fig:Fig1}d).
The three prominent dips in the MoSe$_2$ A exciton energy range (between 1.6 eV and 1.7 eV) have previously been attributed to moiré hybridized excitons, resulting from the near-degeneracy of the conduction-band edges and the subsequent resonant mixing of intralayer and interlayer exciton states \cite{alexeev2019, hXPRB2019}.
Pronounced signatures of moiré-induced exciton hybridization also emerge at higher photon energies (1.75–2.1 eV), spanning the MoSe$_2$ B-exciton and WS$_2$ A-exciton resonances. In the $1.8^{\circ}$ sample, the B exciton of the MoSe$_2$ ML ($\sim$1.85 eV) is replaced by three distinct spectral features at $\sim$1.81 eV ($hX_{B,1}$), $\sim$1.84 eV ($hX_{B,2}$) and $\sim$1.95 eV ($hX_{B,3}$), together with a dip at the energy of the WS$_2$ A exciton ($\sim$2.02 eV). 
Especially for $hX_{B,1}$ and $hX_{B,2}$, the broad linewidths conceal the exact exciton energy, which can be identified more accurately by examining the first derivative of the RC spectrum (see Fig.~S1 in the Supporting Information).
We attribute these features to the moiré-induced hybridization between the intralayer B exciton of MoSe$_2$ and the corresponding bare interlayer exciton (IX$_B$) comprising a hole in the lower spin-orbit-split valence subband of MoSe$_2$ and an electron in the WS$_2$ conduction subband, coupled to MoSe$_2$ by spin-conserving tunnelling (see Fig. \ref{fig:Fig1}c). The near-resonance between these two excitonic configurations, combined with moiré-induced band folding, gives rise to a manifold of optically active hybridized exciton states with different degrees of interlayer admixture.

To test this interpretation, we simulate the RC spectrum of the $1.8^{\circ}$ HS shown in Fig.\ \ref{fig:Fig1}d using a microscopic model that accounts for moiré-induced exciton-band folding and hybridization between intralayer and interlayer excitons \cite{alexeev2019,hXPRB2019}. Further details on the theory can be found in the Methods section.
The calculated exciton energies almost perfectly match the experimental values, supporting the assignment of the higher-energy resonances to strongly hybridized B excitons.
Figure \ref{fig:Fig1}e shows the calculated MoSe$_2$ intralayer and interlayer exciton fractions for each hybridized exciton state in the $1.8^{\circ}$ HS. 
The $X_A$ of WS$_2$ is not shown because it retains a predominantly intralayer character.
The multiple lines near the experimental hX energies represent distinct hybridized exciton states arising from moiré-induced band folding and possessing finite oscillator strength. 
The calculations reveal a pronounced variation in the layer composition of the three resonances. While $hX_{B,1}$ and $hX_{B,2}$ retain a predominantly intralayer character, $hX_{B,3}$ is  mainly interlayer.
The coexistence of spectrally distinguishable excitonic resonances with different admixtures of layer composition makes this high-energy exciton manifold particularly well suited to investigating the microscopic response of exciton hybridization to changes in the interlayer separation. 
The same calculations performed for the $12^{\circ}$ HS confirmed a negligible hybridization (see Fig.~S2 in the Supporting Information).

\subsection{Ultrafast dynamics of high energy moiré hybridized excitons}

\begin{figure}[ht]
	\includegraphics[width=1.0\linewidth,clip]{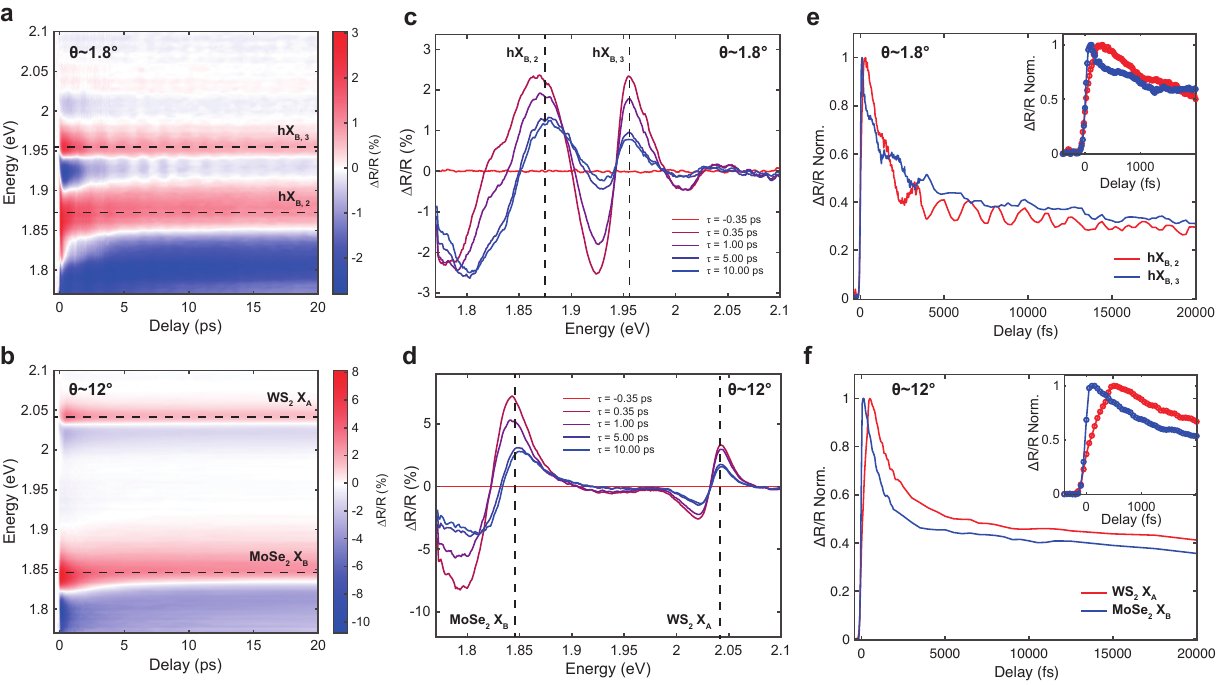}
	\caption{\label{fig:Fig2} \textbf{Ultrafast pump-probe spectroscopy on moiré HSs.} (a,b) Transient reflectivity maps in the spectral region of the $hX_B$ of moiré HSs with small (a) and large (b) twist angle, pumping the samples with narrowband ultrashort pulses tuned at 1.65 eV, in resonance with the A-exciton of MoSe$_2$. (c,d) Spectral cross-sections of the maps in (a) and (b) at different time delays. The small twist angle HS shows more structured transient spectra due to the presence of different hXs with spectrally overlapping transient responses. (e,f) Time traces extracted from (a) and (b) at different exciton energies. The insets show a zoom of the $\Delta R/R$ signal in the first 2 ps.}
\end{figure}

To investigate the ultrafast response of high-energy excitons in MoSe$_2$/WS$_2$ moiré HS, we photoexcite the samples with narrowband ultrashort pulses tuned in resonance with the MoSe$_2$ A exciton ($\sim$1.653~eV), with a fluence of $\sim200\, \mu {\rm J/cm}^2$, and probe the high-energy exciton spectral region. This excitation scheme selectively injects electron–hole pairs into the MoSe$_2$ layer, and it allows us to monitor the response of the higher-energy hybridized excitons with minimal spectral overlap between pump and probe pulses.
Figures \ref{fig:Fig2}a and \ref{fig:Fig2}b display the transient differential reflectivity ($\Delta R/R$) maps as a function of the pump-probe delay for the two different HS. In the $1.8^{\circ}$ HS, the nonlinear signal is dominated by moiré-hybridized excitons. In contrast, for the $12^{\circ}$ HS, hybridization effects are negligible and the response is dominated by ML-like features, specifically the MoSe$_2$ B and WS$_2$ A excitons.

The spectral cross-sections presented in Figures \ref{fig:Fig2}c and \ref{fig:Fig2}d highlight the distinct physical nature of these nonlinear signatures. The transient response of the $12^{\circ}$ HS exhibits the derivative-like lineshapes typically observed around excitonic resonances in isolated TMD MLs, arising from the combined effects of Pauli blocking and the renormalization of excitonic transition energies induced by changes in Coulomb screening \cite{trovatello2022, pogna2016, katsch2020exciton}. In contrast, the transient spectra of the $1.8^{\circ}$ HS are highly structured due to the superposition of multiple positive and negative signals originating from closely spaced hybridized exciton resonances.

The temporal dynamics, extracted from horizontal cross-sections of the $\Delta R/R$ maps, exhibit a finite rise time followed by a multiexponential decay. Superimposed on this incoherent background, the $1.8^{\circ}$ HS displays intense and long-lived coherent oscillations that modulate the $hX_{B,2}$ and $hX_{B,3}$ decay signals. These oscillations cannot be resolved in the $12^{\circ}$ HS above the noise floor (see Fig.~S3 in the Supporting Information). The emergence of a strong oscillatory response in the HS displaying pronounced exciton hybridization suggests a close connection between coherent lattice motion and interlayer electronic coupling.  

We first focus on the incoherent component of the transient optical response. Figures \ref{fig:Fig2}e,f show the exciton dynamics in both HSs over the first few picoseconds, with insets resolving the initial signal buildup. These measurements reveal the influence of intralayer–interlayer exciton hybridization on the formation dynamics. In the $12^\circ$ HS, following selective photoinjection of electron–hole pairs into the MoSe$_2$ layer, phonon-assisted hole transfer to the adjacent WS$_2$ layer induces bleaching of the WS$_2$ intralayer exciton transition through Pauli blocking. This process gives rise to the clearly resolved, delayed buildup at the WS$_2$ $X_A$ resonance over several hundred femtoseconds \cite{Policht2021,Policht2023}. By contrast, the MoSe$_2$ B-exciton response exhibits a pulse-width-limited rise.
The early-time dynamics change markedly in the $1.8^\circ$ HS. Here, the WS$_2$ $X_A$ signal is strongly suppressed, consistent with its reduced spectral weight, and the transient optical response is dominated by the two hybridized exciton resonances, $hX_{B,2}$  and $hX_{B,3}$. Both resonances exhibit a faster rise time than the WS$_2$ $X_A$ response in the large-twist-angle HS, similarly to highly hybridized interlayer excitons in TMD homobilayers \cite{louca2023interspecies,genco2025femtosecond}, although the buildup of $hX_{B,3}$ is slightly delayed relative to that of $hX_{B,2}$. This difference may reflect their distinct degrees of intralayer–interlayer hybridization. In particular, $hX_{B,3}$ has a pronounced interlayer character (see Fig. \ref{fig:Fig1}e). Its longer rise time is therefore consistent with a dependence of the formation dynamics on interlayer admixture. This interpretation is supported by previous studies of TMD homobilayers, in which electric-field tuning of exciton hybridization was accompanied by an increase in the formation time of hybridized excitons \cite{lopriore2025electrically}.

\newpage

\begin{figure}[ht]
	\includegraphics[width=\linewidth,clip]{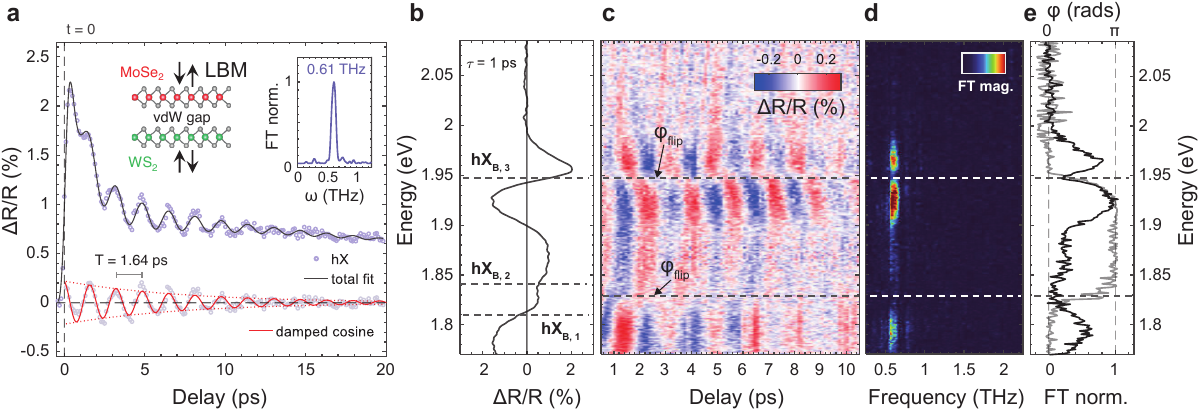}
	\caption{\label{fig:Fig3} \textbf{The HS layer breathing mode strongly modulates the hybridized moiré excitons.} (a) Dynamics measured at 1.96 eV (circles) corresponding to the PB signal of the hX$_{\mathrm{B3}}$ resonance showing coherent oscillations with period, $T$ = 1.64 ps. The solid black line is a fit to the data as described in the main text. The isolated oscillatory component of the transient signal is also shown together with the damped cosine function (red). Inset: Fourier transform (FT) of the coherent component at 1.96 eV showing a single dominant peak at 0.61 THz, which corresponds to the LBM of the HS via a modulation of the van der Waals (vdW) gap. (b) Differential reflectivity spectrum, $\Delta R/R$, measured at 1 ps time delay. The dashed lines mark the PB peaks at the $hX_{\mathrm{B,1}}$, $hX_{\mathrm{B,2}}$ and $hX_{\mathrm{B,3}}$ resonances. (c) Probe photon energy vs time delay map of the isolated oscillatory component. The arrows mark the energies, at which the phase flip $\varphi_{\mathrm{flip}}$ occur. (d) Spectral dependence of the LBM amplitude obtained from the FT magnitude of the data in panel (c). (e) Spectral profile of the FT intensity (black) and phase (grey) at 0.61 THz extracted from the data in panel (c) for the 1.8\degs sample.}
\end{figure}

\begin{figure}[ht]
	\includegraphics[width=1.0\linewidth,clip]{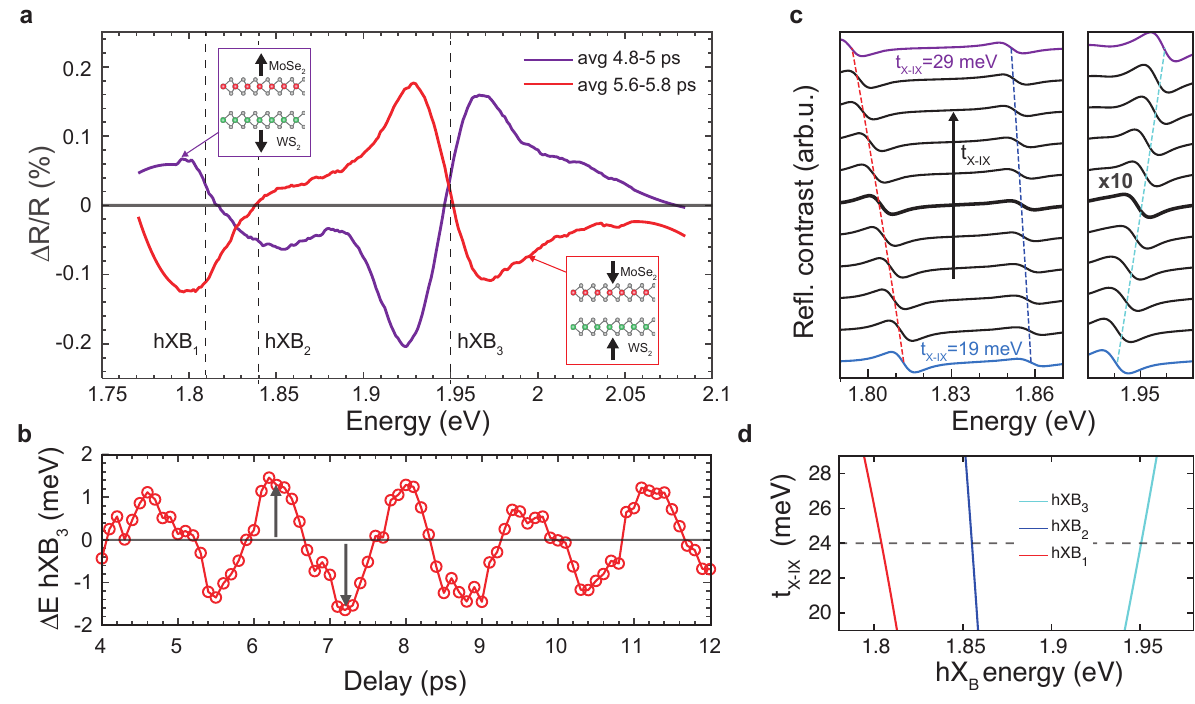}
	\caption{\label{fig:Fig4} \textbf{Coherent oscillations and interlayer exciton hybridization.} (a) Spectra of the isolated oscillatory component of the transient signal in the 1.8\degs HS, averaged in the temporal ranges of maximum opposite oscillation, 4.8-5 ps (purple line) and 5.6-5.8 ps (red line), related to interlayer expansion and compression, respectively. (b) Transient energy shift of the $hX_{\mathrm{B,3}}$ PB peak extracted from Fig.~\ref{fig:Fig2}a. (c) Calculated RC spectra of the 1.8\degs HS increasing or decreasing the exciton hybridization energy ($t_{\rm X-IX}$) with respect to the static fit in Fig.~\ref{fig:Fig1}d (thick line). (d) Calculated hX$_{\mathrm{B}}$ energies versus the exciton hybridization energy $t_{\rm X-IX}$.}
\end{figure}

We now focus on the coherent oscillations that strongly modulate the transient response in the 1.8\degs sample. Figure~\ref{fig:Fig3}a shows the dynamics of the photobleaching (PB) signal associated to the $hX_{\mathrm{B,3}}$ resonance extracted at 1.96 eV (purple dots). Here, we observe that the signal is modulated by intense and long-lived oscillations with a period $T \approx$ 1.64 ps, which remain clearly distinguishable above the noise level for more than 10 ps. The initial amplitude is of the order $\Delta R/R \approx$ 10$^{-3}$ which corresponds to a strong peak-to-peak modulation of $\sim$ 25\% of the maximum incoherent signal.

The solid black line in Figure~\ref{fig:Fig3}a shows a fit to the $hX_{\mathrm{B,3}}$ dynamics using a model that accounts for both the incoherent and the coherent components of the pump-probe signal. The incoherent component is described by an exponential rise, with a characteristic time accounting for the signal buildup, followed by a bi-exponential decay. The coherent component is reproduced by a single damped harmonic oscillator of the form $ \Delta R/R (t) = Ae^{-t/\tau_{\mathrm{damp}}}~\mathrm{cos}(\omega t + \phi)$. The isolated coherent component of the signal (grey dots), obtained by subtracting the incoherent component, is also shown in Figure~\ref{fig:Fig3}a, together with the oscillatory component of the fit (red line). We obtain an oscillation frequency $f=\omega/2\pi = 0.61 \pm 0.01$ THz and a damping time $\tau_{damp} = 8.0 \pm 0.9$ ps, consistent with previous observations of the LBM in MoSe$_2$-WSe$_2$ HS \cite{Li2023} and WSe$_2$ homobilayers \cite{Jeong2016}. We also determine the phase of the oscillations with respect to the driving force, i.e.\ the pump pulse centered at $t = 0$. To correctly reference $t = 0$, we ensure that it coincides with the half-rise time of the $\Delta R/R$ time trace (vertical dashed line), as expected for a pulsewidth-limited response to a Gaussian pump \cite{Trovatello2020a}. We find that the oscillatory component is cosine-like with $\phi = 0$, consistent with a \textit{displacive} excitation mechanism\cite{Zeiger1992} for the LBM. In this picture, photoexcitation modifies the interlayer interaction potential, instantaneously shifting the equilibrium separation between the two MLs and launching a coherent out-of-plane vibration around the new equilibrium position.

The inset of Figure \ref{fig:Fig3}a shows the Fourier transform (FT) of the coherent component of the $hX_{B,3}$ transient signal over the full measurement window. The FT confirms the time-domain fitting results, revealing a single dominant oscillatory component at $f \approx$ 0.61 THz ($\approx$ 20.4 cm$^{-1}$). This frequency is lower than those of the intralayer acoustic modes reported in multilayer TMDs ($\geq$ 50 cm$^{-1}$) \cite{Jeong2016}. We attribute these coherent oscillations to a LBM, as also confirmed by Raman measurements (see Supplementary Information). Such modes have previously been observed to modulate the pump–probe response of WSe$_2$/WS$_2$ and MoSe$_2$/WSe$_2$ heterobilayers, with frequencies that are nearly independent of twist angle \cite{Li2023,Kim2024}. This behaviour distinguishes them from moiré phonons arising from the folding of the phonon dispersion into the moiré Brillouin zone, whose frequencies are expected to depend strongly on twist angle \cite{Lin2018,Quan2021,Lu2022}.
We also observe coherent oscillations at the LBM frequency in the low-energy A-exciton spectral region of our $1.8^\circ$ HS (see Fig.~S5 in the Supporting Information). Although weaker than those observed in the B-exciton manifold, these oscillations are most pronounced for the resonance with the largest interlayer contribution. This correlation between the coherent optical response and the interlayer character of the excitonic states provides additional evidence for the central role of interlayer hybridization in mediating exciton–phonon coupling in our HS.

While the oscillation frequency identifies the underlying lattice vibration, the spectral dependence of its amplitude and phase provides information on the microscopic mechanism through which the LBM couples to the excitonic transitions.
Our broadband probe pulse enables us to spectrally resolve both quantities across the entire manifold of hybridized B excitons (see Figure~\ref{fig:Fig3}b-e). Figure~\ref{fig:Fig3}c shows the isolated coherent component over the entire measured spectral range. Remarkably, the oscillations exhibit two abrupt phase flips at approximately 1.82 eV and 1.95 eV, marked by the dashed lines. Such phase reversals are characteristic of a coherent modulation of an optical transition energy \cite{Sayers2022}, including excitonic resonances in semiconductors \cite{Mor2021,Sayers2023}. 

For a resonance undergoing a rigid energy shift, the oscillatory signal changes sign across the resonance, giving rise to a minimum in the oscillation amplitude accompanied by a $\pi$-phase reversal. The simultaneous measurement of the amplitude and phase consequently allows us to reconstruct the relative directions of the coherent energy shifts of different excitonic transitions. The probe photon energy dependent Fourier analysis in Figure~\ref{fig:Fig3}d, and the corresponding intensity profile at 0.61 THz in Figure~\ref{fig:Fig3}e (black line), show that the coherent response is strongest near the hybridized B excitons, $hX_{\mathrm{B,1}}$ and $hX_{\mathrm{B,3}}$, and weaker near $hX_{\mathrm{B,2}}$. Two pronounced amplitude minima where the FT signal approaches zero coincide with the phase reversal. The higher energy minimum closely matches the $hX_{\mathrm{B,3}}$ resonance. 
By contrast, a single phase reversal at approximately 1.825 eV lies between $hX_{\mathrm{B,1}}$ and $hX_{\mathrm{B,2}}$. We tentatively attribute this shared minimum to the spectral overlap of their coherent responses and to energy shifts in the same direction, as discussed below.

The most significant feature of the spectrally resolved oscillatory response is the opposite orientation of the phase reversals associated with the predominantly intralayer ($hX_{\mathrm{B,1}}$ and $hX_{\mathrm{B,2}}$) and interlayer ($hX_{\mathrm{B,3}}$) exciton branches.
This behavior is more clearly displayed in Fig. \ref{fig:Fig4}a, which shows the spectra of the isolated oscillatory component of the transient signal averaged over two distinct temporal windows: 4.8–5.0 ps and 5.6–5.8 ps, separated by approximately half of the LBM oscillation period. 
In the first temporal window, upon increasing the photon energy, the signal changes from positive to negative moving through the $hX_{\mathrm{B,1}}$ and $hX_{\mathrm{B,2}}$ region, whereas it exhibits a negative-to-positive profile across $hX_{\mathrm{B,3}}$. After half an oscillation period, the signs of both derivative-like spectral features are reversed. 
These derivative-like line shapes are consistent with oppositely directed energy shifts of the hybridized excitons, which move closer or further apart in energy from each other during the first and second temporal windows, respectively.
We attribute this effect to a dynamic modulation of the interlayer exciton hybridization driven by the LBM within the HS. 

To investigate the origin of these pronounced spectral modulations and their opposite energy shifts, we employ the microscopic model of coupled intralayer and interlayer excitons that accounts for exciton-band folding induced by the moiré superlattice. We use this framework to calculate the reflectance contrast of the HS. A key parameter is the exciton hybridization energy, $t_{\rm X-IX}$, which quantifies the coherent coupling between intralayer and interlayer excitons mediated by interlayer electron tunnelling. This coupling is determined by the conduction-band tunnelling amplitude \(t_c\), and the overlap of the excitonic relative-motion wavefunctions, including the momentum mismatch associated with the twist angle. For the HS investigated here, we estimate \(t_{\mathrm{X-IX}}=24\) meV and \(t_c=45\) meV (see Methods).
Very recently, coherent LBMs leading to pronounced oscillations in the optical response of lower-energy localized moiré excitons have also been reported in MoSe$_2$/WS$_2$ heterobilayers with a twist angle of approximately 59\degs \cite{Park2026}.
In this work, using a continuum model of localized intralayer moiré excitons derived from the MoSe$_2$ A exciton, they reproduced the relative oscillatory responses of three excitonic resonances through a periodic modulation of the moiré potential amplitude of approximately 50 $\mu eV$, without explicitly resolving the microscopic origin of this modulation.
Within our framework, we account for the observed oscillations and their phase by assuming that the LBM, by periodically changing the interlayer separation, modulates the coherent coupling between intralayer and interlayer excitons.
This modulation naturally produces oppositely directed shifts of the hybridized exciton resonances. Figure \ref{fig:Fig4}c shows the calculated RC spectra for values of \(t_{X-IX}\) above and below the estimated equilibrium value. Increasing \(t_{X-IX}\) redshifts the two lower-energy hybridized B excitons and blueshifts the highest-energy resonance, whereas decreasing the coupling reverses these shifts. To quantify the energy modulation, we fit the $\Delta R/R$ signal associated with \(hX_{B,3}\), whose greater spectral separation from the other two resonances allows a more reliable extraction of its energy shift. This analysis yields an oscillatory energy-shift amplitude of approximately \(1.5\) meV.
To quantify the dynamic variation in the tunneling constant associated with this excitonic shift, we plot the $hX_B$ energies against the interlayer tunneling constant in Fig.~\ref{fig:Fig4}d. By linearizing the calculated dependence of the $hX_{\mathrm{B,3}}$ energy around the equilibrium coupling $t_{X-IX}$=24 meV, we extract a slope m=1.77, giving an estimated $\Delta t_{X-IX}$ of approximately $0.85\,{\rm meV}$ for the experimental energy-shift amplitude of $\sim 1.5$ meV.

\section{Discussion}\label{sec:Discussion}

In summary, we have investigated the ultrafast non-equilibrium response and interlayer coupling of high-energy moiré-hybridized B-excitons in MoSe$_2$/WS$_2$ HSs using broadband transient reflectivity spectroscopy. In the small twist-angle ($1.8^\circ$) heterostructure, we observe intense and long-lived coherent oscillations in the transient differential reflectivity at $\sim 0.61$~THz, with an amplitude of up to $\sim 25\%$ of the maximum incoherent signal. Within our experimental sensitivity, these oscillations are absent in the large-twist-angle (12$^\circ$) heterostructure, where exciton hybridization is strongly suppressed. We attribute these oscillations to the modulation of the hybridized exciton resonances by the layer breathing mode. 
The broadband nature of our measurements provides access to the spectral dependence of both the amplitude and phase of the coherent oscillations, enabling us to investigate the microscopic mechanism underlying the exciton–phonon interaction. In particular, the observation of oppositely directed energy shifts of differently hybridized excitonic resonances provides a characteristic spectroscopic signature of dynamically modulated excitonic level repulsion. 
Spectrally resolved phase analysis and zone-folding theoretical calculations support a physical picture in which out-of-plane vibrational motion periodically modulates the van der Waals gap. This modulation dynamically alters the interlayer tunneling matrix element for conduction electrons, $t_c$, and, consequently, the coupling strength between intralayer and interlayer excitons. The measured energy modulation of approximately 1.5 meV of the predominantly interlayer resonance corresponds, within our microscopic model, to a variation of the exciton hybridization strength of approximately 0.85 meV, equivalent to $\sim$3.5$\%$ of its equilibrium value. Tracking the oscillation phase further suggests that photoexcitation induces an initial compression of the heterostructure. 

Our findings provide a microscopic perspective on the dynamical control of moiré excitons by coherent lattice vibrations. Park \textit{et al.} \cite{Park2026}  recently reported the coherent modulation of the three localized intralayer moiré excitons in a MoSe$_2$/WS$_2$ heterobilayer with a different stacking configuration. In their work, the relative oscillatory responses of three exciton resonances were reproduced by introducing a time-dependent amplitude of the moiré potential in a continuum exciton Hamiltonian. However, the microscopic electronic mechanism underlying this modulation remained unresolved. Here, by exploiting the resonant hybridization between intralayer and interlayer excitons, we gain direct spectroscopic access to the microscopic interplay between coherent lattice motion and interlayer electronic coupling. In particular, the different layer compositions of the hybridized exciton branches provide an internal spectroscopic reference for resolving the periodic modulation of their mutual energy separation. The observation of oppositely directed energy shifts, together with microscopic theoretical calculations, reveals a dynamic modulation of excitonic level repulsion driven by interlayer carrier tunnelling. Our results thus establish a microscopic link between coherent atomic motion and the quantum-mechanical hybridization of excitonic states, opening a new route towards ultrafast control of the moiré exciton Hamiltonian. 

More generally, our results highlight the exceptional sensitivity of resonantly hybridized excitons to coherent interlayer vibrations. Close to resonance, even small variations in the interlayer tunnelling amplitude can produce appreciable changes in the energy splitting of the hybridized states. Away from resonance, the same modulation can also modify their intralayer and interlayer admixtures, with corresponding changes in oscillator strength, permanent electric dipole moment and sensitivity to external electric fields. This opens the intriguing possibility of dynamically controlling both the optical and electrostatic properties of moiré excitons through coherent lattice motion.


Looking forward, our work establishes coherent phonon driving as an effective mechanism for the ultrafast, dynamic manipulation of interlayer exciton hybridization and electronic band engineering in moiré superlattices. Extending this optical control to electrostatically gated heterostructures could provide an all-optical means of dynamically modulating strongly correlated states, Mott insulators, and topological quantum phases on femtosecond timescales. Furthermore, exploiting coherent layer  breathing modes could lead to advances in coherent strain engineering, dynamic moiré potential tuning, and the development of high-frequency moiré opto-phononic devices.

\section{Methods}\label{sec:Methods}

\subsection{Samples fabrication}
Fully hBN encapsulated MoSe$_2$/WS$_2$ samples were fabricated using poly-methyl-methacrylate(PMMA)-assisted dry-peel transfer. To minimize contamination, heterostructures were fabricated using a remotely controlled micromanipulation setup placed inside an argon chamber with <0.1 p.p.m. O$_2$ and H$_2$O. The bulk MoSe$_2$ and WS$_2$ crystals were mechanically exfoliated onto a 90 nm layer of PMMA coated on a silicon wafer. MLs were then identified via optical microscopy. Crystals that had adjacent straight edges at 0$^\circ$, 60$^\circ$ or 120$^\circ$ to one another (indicating one of the crystallographic axes) were then selected and picked up onto an hBN film (less than around 10 nm thickness) held by a PMMA membrane. During the transfer of the second TMD layer the edges were aligned to within 2$^\circ$ of the desired angle and finally transferred onto another hBN film (less or around 20 nm thickness) exfoliated onto an oxidized silicon wafer to achieve full encapsulation. To prevent spontaneous rotation of the TMD layers and deterioration of MoSe$_2$ crystalline quality we avoided exposing the heterostructures to the temperatures greater than 70$^\circ$C.

\subsection{Static and time-resolved optical spectroscopy}
For the transient reflectivity measurements, we use broadband ultrashort frequency tunable visible pump and probe pulses, delivered collinearly and focused by a lens to a $\sim\,3\mu{\rm m}$ diameter on the sample. Our setup is powered by an amplified Ti:sapphire laser generating 100 fs pulses at 800 nm (1.55 eV) with 2 mJ energy and 2 kHz repetition rate. A fraction of the laser output is used to drive an optical parametric amplifier (OPA) pumped at 400 nm (3.1 eV) by the second harmonic of the laser, generating broadband visible pulses \cite{cerullo1998sub}, with a duration of $\sim$120 fs. The pump pulses are modulated by a mechanical chopper at 500 Hz. For the broadband probe pulses, a white-light continuum is generated by focusing the 800 nm laser output on a 1-mm-thick sapphire plate \cite{alfano2016supercontinuum}. The probe beam is sent to a mechanical delay line which controls the delay between pump and probe pulses. The pump and probe pulses are then collinearly combined by a 1-mm-thick beam splitter and focused on the sample using an objective lens with 8 mm focal length (NA=0.3). The sample is mounted in a closed-cycle He cryostat reaching 8K. The spatial overlap of sample and collinear pump and probe beams is obtained by a three-axis (xyz) translation stage coupled to a home-built imaging system consisting of a white LED, for illumination, and a CMOS camera included in the optical path. In order to measure the $\Delta\mathrm{R}/\mathrm{R}$ spectra, the probe beam reflected by the sample is collected by the objective lens and delivered, via an additional beam splitter, to a dispersive spectrometer with a CCD camera (Princeton Instruments PIXIS 100).
The setup is also equipped with a CW 532 nm diode laser and a fiber-coupled broadband tungsten white lamp for the static optical characterization of the sample (photoluminescence and RC). 

\subsection{Theoretical modelling of moir\'e hybridised excitons}
The moir\'e hybridized exciton spectra were computed using the zone-folding scheme described in Refs.\ \cite{alexeev2019,hXPRB2019}. We worked on the basis of non-hybridised, $1s$ spin-singlet valley excitons, consisting of the two intralayer A excitons $X_{A,\lambda}(\kk)$ ($\lambda={\rm MoSe}_2,\,{\rm WS}_2$, labeled MoSe${}_2$ $X_{\rm A}$ and WS${}_2$ $X_{\rm A}$ in the main text), the two intralayer B excitons $X_{B,\lambda}(\kk)$ (MoSe${}_2$ $X_{\rm B}$ and WS${}_2$ $X_{\rm B}$ in the main text), and the interlayer excitons $Y_{A}(\kk)$ and $Y_{B}(\kk)$ (IX$_A$ and IX$_B$, respectively), with $\kk$ the exciton center of mass momentum. $Y_A$ ($Y_B$) contains a WS${}_2$ electron, and a hole from the higher (lower) spin-polarised MoSe${}_2$ valence band. The latter is sketched in Fig.\ \ref{fig:Fig1}\textbf{c}. Since the labels A and B refer to different spin compositions, we assume that they represent independent subspaces never mixed by the moir\'e potential. This is equivalent to neglecting spin-flip perturbations.

The basis exciton dispersions are ($\epsilon={\rm A,\,B}$)
\begin{equation*}
    E_{{\rm X};\epsilon,\lambda}(\kk) = E_{\epsilon,\lambda} + \frac{\hbar^2 k^2}{2M_{\epsilon,\lambda}},\quad E_{{\rm Y};\epsilon}(\kk) = E_{Y;\epsilon} + \frac{\hbar^2 (\kk - \Delta\KK)^2}{2M_{Y;\epsilon}}, 
\end{equation*}
where $\Delta \KK$ is the mismatch between the MoSe${}_2$ and WS${}_2$ valleys; $E_{X;\epsilon,\lambda}$ and $E_{Y;\epsilon}$ are the corresponding exciton energy minima; and $M_{\epsilon,\lambda}$ and $M_{Y;\epsilon}$ are the exciton effective masses.

We treat the intralayer exciton energies as sample dependent, and extract their energy minima from the reflectance contrast measurements of the aligned ($1.8^\circ$) and twisted ($12^\circ$) samples at regions where the two layers do not overlap. For the aligned sample we found $E_{A,{\rm MoSe}_2}=1.632$ eV, $E_{A,{\rm WS}_2}=2.006$ eV, $E_{B,{\rm MoSe}_2}=1.848$ eV and $E_{B,{\rm WS}_2}=2.315$ eV. We took the energy minimum of interlayer exciton ${\rm IX}_{1}$ from Ref.\ \cite{alexeev2019} as $E_{{\rm Y,A}}=E_{A,{\rm MoSe}_2}+0.013\,{\rm eV}$. Finally, $E_{{\rm Y,B}}$ had to be obtained from the numerical fitting to experiments, as described below. Effective masses $M_{A,\lambda}$ and $M_{{\rm Y,A}}$ were obtained from experimental measurements of the electron and hole effective masses reported in Refs.\ \cite{mcMoSe2,nguyen2019}, and a density functional theory estimate of the WS${}_2$ conduction band reported in \cite{kormanyos2015}. We assumed that the B exciton masses are equal to their A exciton counterparts, leading to $M_{\epsilon,{\rm MoSe}_2}=1.3\,m_0$, $M_{\epsilon,{\rm WS}_2}=M_{{\rm Y};\epsilon}=0.77\,m_0$, with $m_0$ the free electron mass.

Given the near resonance between $X_{A,{\rm MoSe}_2}$ and $Y_{\rm A}$ found in Ref.\ \cite{alexeev2019}, and the similar condition expected for $X_{B,{\rm MoSe}_2}$ and $Y_{\rm B}$, we approximated the moir\'e potential for excitons by its interlayer carrier tunnelling component. This term, by now well established as the leading contribution to the moir\'e potential in this HS \cite{alexeev2019,polovnikov2024field}, mixes intra- and interlayer excitons with momenta differing by a reciprocal vector of the moir\'e superlattice, as described at length in Ref.\ \cite{hXPRB2019}. In this scheme, $Y_{\epsilon}$ hybridises with $X_{\epsilon,{\rm MoSe}_2}$ through the electron tunnelling Hamiltonian
\begin{equation*}
    H_{\rm e} = \sum_{\ell=0}^2\delta_{\kk,\kk'+C_3^\ell \Delta\KK}\left[ t_{e,A}\,X_{A,{\rm MoSe}_2}^\dagger(\kk) Y_{{\rm A}}(\kk') + t_{e,B}\,X_{B,{\rm MoSe}_2}^\dagger(\kk) Y_{\rm B}(\kk') + {\rm H.c.} \right],
\end{equation*}
and with $X_{\epsilon,{\rm WS}_2}$ through hole tunnelling Hamiltonian
\begin{equation*}
    H_{\rm h} = -\sum_{\ell=0}^2\delta_{\kk,\kk'+C_3^\ell \Delta\KK}\left[ t_{h,A}^*\,X_{A,{\rm WS}_2}^\dagger(\kk) Y_{\rm A}(\kk') + t_{h,B}\,X_{B,{\rm WS}_2}^\dagger(\kk) Y_{\rm B}(\kk') + {\rm H.c.} \right],
\end{equation*}
the former being near resonant, and hence dominant.  Note that we have allowed different hybridisation coefficients for A and B excitons. $t_{e,A}$ and $t_{h,A}$ were taken from Ref.\ \cite{alexeev2019}, whereas $t_{e,{\rm B}}$ and $t_{h,{\rm B}}$ were used as fitting parameters. They are related to the interlayer conduction and valence band tunneling energies, $t_c$ and $t_v$, as discussed in Section VI of Ref.\ \cite{hXPRB2019}. Briefly,
\begin{equation}\label{eq:tc_tXIX}
\begin{split}
    t_{\rm e,B}=&\frac{4t_{c}}{a_{\rm B,MoSe_2}a_{\rm Y;B}}\left(\frac{a_{\rm B,MoSe_2}+a_{\rm Y;B}}{a_{\rm B,MoSe_2}a_{\rm Y;B}} \right)\left[ \left(\frac{a_{\rm B,MoSe_2}+a_{\rm Y;B}}{a_{\rm B,MoSe_2}a_{\rm Y;B}} \right) + \left(\frac{m_{\rm v,MoSe_2}\Delta K}{m_{\rm v,MoSe_2}+m_{\rm c,WS_2}} \right)^2\right]^{-3/2},\\
    t_{\rm h,B}=&\frac{4t_{v}}{a_{\rm B,WS_2}a_{\rm Y;B}}\left(\frac{a_{\rm B,WS_2}+a_{\rm Y;B}}{a_{\rm \rm B,WS_2}a_{\rm Y;B}} \right)\left[ \left(\frac{a_{\rm B,WS_2}+a_{\rm Y;B}}{a_{\rm B,WS_2}a_{\rm Y;B}} \right) + \left(\frac{m_{\rm c,WS_2}\Delta K}{m_{\rm v,MoSe_2}+m_{\rm c,WS_2}} \right)^2\right]^{-3/2},
\end{split}
\end{equation}
with $a_{\rm B,MoSe_2}=15\,\text{\AA}$, $a_{\rm B;WS_2}=22\,\text{\AA}$ and $a_{Y;B}=39\,\text{\AA}$ the Bohr radii of the corresponding excitons, computed numerically using the methods of Refs.\ \cite{Soltero2020,viner2021excited}, and $m_{\rm v,MoSe_2}=0.8\,m_0$ and $m_{\rm c,WS_2}=0.27\,m_0$ are the valence and conduction effective masses of the corresponding layers \cite{mcMoSe2,nguyen2019,kormanyos2015}.

The moir\'e exciton hybridization Hamiltonian was solved numerically by the zone folding method, projecting the momentum states of all excitons onto the moir\'e Brillouin zone, defined by the twist-angle-dependent moir\'e reciprocal vectors ($m=1,2$) $\mathbf{g}_m=\mathbf{G}^{\rm WS_2}_m - \mathbf{G}^{\rm MoSe_2}_m$, with $\mathbf{G}_m^{\lambda}$ the fundamental reciprocal vectors of the two layers. The basis size (number of foldings) was increased until convergence was achieved for the first 10 energy bands (band bottom and width), with a tolerance of $1\,{\rm meV}$.

The RC spectra were computed as the Kramers-Kr\"onig transform of the absorption spectra, the latter obtained following Appendix B of Ref.\ \cite{hXPRB2019}. This was in turn fitted to the experimental RC spectra, taking $t_{e,B}$, $t_{h,B}$ and $E_{Y;B}$ as fitting parameters, by matching the local minima of the first derivative of each RC line shape, using a smoothened version of the experimental data. The values obtained were $t_{\rm e,B}=24\,{\rm meV}$, $t_{\rm h,B}=66\,{\rm meV}$ and $E_{Y;B}=1.938\,{\rm eV}$. With this, Eq.\ \eqref{eq:tc_tXIX} sets $t_c\approx 45\,{\rm meV}$.





\section{Additional Information}

Supplementary Information is available for this paper.

\section{Acknowledgements}

\noindent AG, SDC and GC acknowledge funding from the European Horizon EIC Pathfinder Open programme under grant agreement no. 101130384 (QUONDENSATE).
This work has been supported by the “Dipartimento di Eccellenza” program (2023-2027) at the Department of Physics of the University of Pisa (CUP I57G22000720004).
AIT, DJG and XH thank EPSRC grants EP/V006975/1, EP/V007696/1, EP/V026496/1, EP/S030751/1.
RG acknowledges support of ERC Consolidator grant QTWIST (no. 101001515), European Quantum Flagship Project 2DSIPC (no. 820378) and EPSRC (grant numbers EP/V007033/1, EP/V026496/1 and EP/Z531121/1).

\section{Author contributions}

AG, CJS and DART conceived the project. AG and CJS carried out the optical spectroscopy experiments with contribution from AB, CL and DW. DART developed the theory. XH, DJG, AW, MJH and RG provided the 2D samples. KW and TT synthesized the high quality hBN. AG, CJS and DART analyzed the data with contribution from SDC, AIT and GC. AG, CJS, DART and SDC wrote the manuscript with contribution from all other co-authors. RG, DW, GC, AIT and SDC managed various aspects of the project. GC, AIT and SDC supervised the project.

\section{Competing interests}

\noindent The authors declare no competing interests.

\bibliography{biblio}

\end{document}